\documentclass[cameraready]{Interspeech}
\title{Audio-NSP: Data-Centric Semi-Autoregressive Generation for Large Audio-Language Models}

\author[affiliation={1}, equalcontribution]{Liang}{Cao}
\author[affiliation={2}, equalcontribution]{Xize}{Cheng}
\author[affiliation={2}]{Dongjie}{Fu}
\author[affiliation={1}]{Weihao}{Wu}
\author[affiliation={3}]{Fuming}{You}
\author[affiliation={1},correspondingauthor]{Zhiyong}{Wu}
\author[affiliation={3}]{Haifeng}{Hu}
\address{
    $^1$ Shenzhen International Graduate School, Tsinghua University, China\\
    $^2$ Zhejiang University, China\\
    $^3$ Tencent, China
}

\email{cao-l24@mails.tsinghua.edu.cn, chengxize@zju.edu.cn,  zywu@se.cuhk.edu.hk }


\usepackage{comment}
\usepackage{subfigure}
\usepackage{booktabs} 
\usepackage{multirow}

\begin{document}

\maketitle

\begin{abstract}
    Large Audio-Language Models (LALMs) suffer from high latency due to the autoregressive decoding of long audio sequences. We propose Audio-NSP (Next Sequence Prediction), a framework that activates semi-autoregressive parallel generation in pre-trained LALMs solely through data-centric Supervised Fine-Tuning. By restructuring training sequences with blockwise attention, Audio-NSP enables simultaneous multi-token prediction without architectural modifications. Crucially, applying this to audio reveals a decoding dilemma caused by the entropy gap between deterministic text and highly variable audio tokens. To resolve this, we introduce a modality-aware dynamic truncation strategy. It applies strict thresholds for text and lenient thresholds for audio, preventing degeneration into single-step decoding while preserving fidelity. Experiments show Audio-NSP achieves speedups of up to 3.42x while significantly outperforming Multi-Token Prediction baselines in quality preservation.
\end{abstract}

\section{Introduction}

The speech processing field is converging on Large Audio-Language Models (LALMs)  \cite{kyutai2024moshi,zeng2024glm4,xu2025qwen25omnitechnicalreport,kimiteam2025kimiaudiotechnicalreport,funaudiochat2025}. While integrating speech and text into a shared autoregressive backbone enables seamless interaction, its deployment is bottlenecked by inference latency. Discrete audio sequences are orders of magnitude longer than text, making token-by-token decoding prohibitively slow. Thus, enabling parallel decoding is imperative.

Achieving parallel generation typically involves Non-Autoregressive (NAR) paradigms  \cite{borsos2023soundstormefficientparallelaudio,wang2025maskgct,zhou2025diffalargelanguagediffusion,zhou2026diffa2practicaldiffusionlarge} or auxiliary autoregressive techniques. However, applying these to LALMs presents severe challenges. Native NAR architectures require pre-training from scratch, destroying the inherent cross-modal reasoning abilities of the foundation model. Alternatively, Multi-Token Prediction (MTP)  \cite{cai2024medusasimplellminference,long2025vitaaudiofastinterleavedcrossmodal} and Speculative Decoding  \cite{leviathan2023fastinferencetransformersspeculative,wei2025specasracceleratingllmbasedautomatic} preserve the backbone but introduce separate draft models or prediction heads, increasing memory overhead. More importantly, employing lightweight auxiliary heads for aggressive multi-token prediction struggles to model complex continuous acoustic mappings, often causing severe quality degradation in audio tasks.

To overcome this, we propose Audio-NSP (Next Sequence Prediction). Inspired by data-centric text generation like SDLM  \cite{liu2025sequentialdiffusionlanguagemodels} and Block Diffusion  \cite{arriola2025blockdiffusioninterpolatingautoregressive}, Audio-NSP extends standard next-token prediction to generating a dynamic-length sequence simultaneously. It activates block-wise parallel generation solely through data-centric Supervised Fine-Tuning (SFT). By restructuring sequences,  customizing attention masks and adjusting loss function, our method achieves parallel decoding with zero parameter overhead.

However, seamlessly applying parallel generation to unified models faces a severe decoding dilemma due to modal asymmetry. Text generation is tightly constrained by semantics and exhibits low entropy, whereas speech exhibits an inherent one-to-many mapping \cite{ren2022fastspeech2fasthighquality,borsos2023audiolmlanguagemodelingapproach}, resulting in high entropy. Consequently, applying a strict text-calibrated confidence threshold to audio shrinks the dynamic sequence length to one, degenerating the process into standard autoregressive decoding with no speedup. Conversely, employing fixed-step parallel decoding forces predictions across highly uncertain acoustic boundaries, severely destroying audio fidelity.

We address this with a modality-aware dynamic truncation strategy. By differentiating between semantic text and acoustic audio tokens, this mechanism adaptively adjusts the generation step size: accelerating in high-confidence regions while reverting to fine-grained steps during high-entropy transitions, thereby balancing inference speed and fidelity. Our main contributions are summarized as follows:
\begin{itemize}
    \item We propose Audio-NSP, a data-centric semi-autoregressive framework for LALMs. It enables parallel decoding via data-centric SFT, requiring zero structural modifications.
    \item We identify the decoding dilemma caused by modal entropy gaps and resolve it via modality-aware dynamic truncation.
    \item Audio-NSP achieves significant speedups of up to 3.42$\times$ with superior quality preservation compared to MTP baselines across understanding and synthesis tasks.
\end{itemize}

\begin{figure*}[t]
\centering
\subfigure[]{
\begin{minipage}[t]{0.45\textwidth}
\centering
\includegraphics[width=\textwidth]{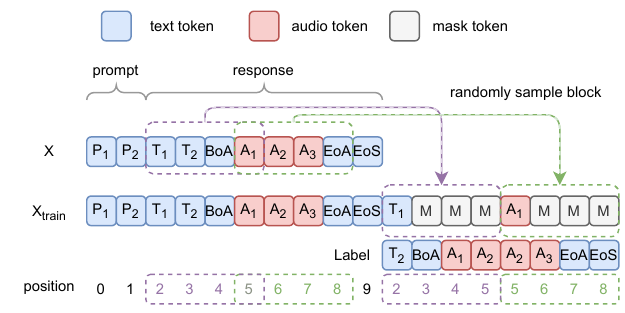}
\end{minipage}%
}%
\subfigure[]{
\begin{minipage}[t]{0.25\textwidth}
\centering
\includegraphics[width=\textwidth]{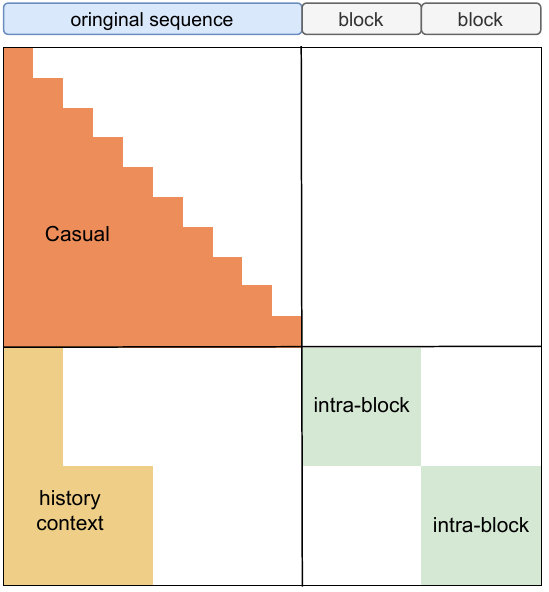}
\end{minipage}%
}%
\subfigure[]{
\begin{minipage}[t]{0.29\textwidth}
\centering
\includegraphics[width=\textwidth]{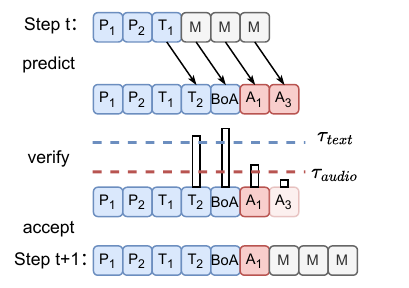}
\end{minipage}
}%
\centering
 \caption{Overview of Audio-NSP. \textbf{(a) Training sequence construction:} Sampled anchor-mask blocks are appended to the original sequence, with positional embeddings kept at their original logical positions and labels aligned to shifted ground-truth tokens. \textbf{(b) Customized attention mask:} The top-left area (orange) keeps causal attention for the prefix; the bottom-left area (yellow) lets each block attend to its historical context; the bottom-right area (green) enables bidirectional intra-block visibility while isolating different blocks. \textbf{(c) Inference cycle:} The model predicts a block in parallel, applies modality-aware dynamic truncation using strict $\tau_{text}$ and lenient $\tau_{audio}$ Top-1 thresholds, and accepts a variable number of tokens for the next step.}
  \label{fig:methods}
\end{figure*}

\section{Related work}
\textbf{LALMs and NAR Paradigms.} Recent LALMs, such as GLM-4-Voice \cite{zeng2024glm4}, Kimi-Audio \cite{kimiteam2025kimiaudiotechnicalreport}, and FunAudioChat \cite{funaudiochat2025}, unify speech and text via shared autoregressive decoders. They achieve strong cross-modal reasoning but suffer from high latency due to excessively long audio sequences \cite{zhang2024speechtokenizerunifiedspeechtokenizer}. While native NAR models like SoundStorm \cite{borsos2023soundstormefficientparallelaudio}, MaskGCT \cite{wang2025maskgct}, and DIFFA \cite{zhou2025diffalargelanguagediffusion,zhou2026diffa2practicaldiffusionlarge} offer parallel decoding, they are typically limited to specific audio tasks. Adapting generalist LALMs to NAR architectures incurs prohibitive data and compute costs compared to accelerating existing autoregressive models.

\textbf{Accelerating Autoregressive Inference.} Techniques such as Speculative Decoding (e.g., SpecASR  \cite{wei2025specasracceleratingllmbasedautomatic}) and MTP (e.g., Medusa  \cite{cai2024medusasimplellminference} and VITA-Audio  \cite{long2025vitaaudiofastinterleavedcrossmodal}) generate multiple tokens per step but introduce architectural complexity and memory overhead. Moreover, lightweight draft heads struggle to maintain acoustic fidelity for long audio sequences. In text, data-centric semi-autoregressive approaches like SDLM  \cite{liu2025sequentialdiffusionlanguagemodels} enable parallel block generation without structural modifications. However, no prior work explores this paradigm in LALMs or addresses the inherent modal asymmetry and entropy gap, which Audio-NSP directly solves.

\section{Methods}
\subsection{Training sequence construction}

To enable efficient parallel generation without compromising the LALM's pre-trained autoregressive capabilities, we append multiple prediction blocks to the original sequence.

Formally, let $\mathcal{X} = \{x_1, x_2, \dots, x_L\}$ denote the original interleaved sequence of length $L$, where $x_i$ can be a text or audio token. As illustrated in Fig~\ref{fig:methods}(a), we randomly sample a set of $K$ starting indices $\mathcal{I} = \{t_1, t_2, \dots, t_K\}$ from the response part of $\mathcal{X}$. For each start index $t_k \in \mathcal{I}$, we construct an Anchor-Mask Block $B^{(k)}$ of length $W$. This block consists of the anchor token $x_{t_k}$ followed by $W-1$ learnable mask tokens $\mathbb{M}$. The final training input sequence $\mathcal{X}_{train}$ is constructed by concatenating the original sequence with all $K$ blocks: 
\begin{align}
  \mathcal{X}_{train} = [\mathcal{X} || B^{(1)} || \dots || B^{(K)}]
  \label{equation:eq5}
\end{align}
where $||$ represents concatenation. To ensure the model processes the appended blocks at their correct logical positions, their positional embeddings $P(\cdot)$ are explicitly assigned to match the original sequence positions. Specifically, for the anchor token $x_{t_k}$ and its subsequent mask tokens $\mathbb{M}_j$ ($1 \le j < W$) in block $B^{(k)}$, their positional IDs are $P(x_{t_k}) = t_k$ and $P(\mathbb{M}_j) = t_k + j$.
    
\subsection{Attention mask and loss design}

To train multiple blocks simultaneously without inter-block interference, we design a customized Attention Mask $A$. Conceptually, the original sequence retains standard causal attention, while the appended blocks can attend to their actual historical prefix and other positions within the same block.

Formally, for a query token at index $i$ and a key token at index $j$ in $\mathcal{X}_{train}$, let $t_k$ denote the original starting index of block $B^{(k)}$. As illustrated in Fig~\ref{fig:methods}(b), the mask $A_{i,j} \in \{0,1\}$ is defined as:
\begin{align}
A_{i,j} = 
\begin{cases} 
1, & \text{if } i, j \in \mathcal{X} \text{ and } j \le i \\
1, & \text{if } i \in B^{(k)}, j \in \mathcal{X} \text{ and } j \le t_k \\
1, & \text{if } i, j \in B^{(k)} \\
0, & \text{otherwise}
\end{cases}
\label{eq:attn_mask}
\end{align}

The training objective is to predict the corresponding shifted ground-truth sequence $y^{(k)} = [x_{t_k+1}, \dots, x_{t_k+W}]$ for each block. The loss is computed solely on the mask tokens using standard Cross-Entropy (CE):
\begin{align}
  \mathcal{L} = \frac{1}{K \cdot W} \sum_{k=1}^{K} \sum_{j=0}^{W-1} \text{CE}\left( P_\theta(\cdot \mid \mathcal{V}_{k,j}), \ x_{t_k+j+1} \right)
  \label{equation:eq4}
\end{align}
where $\mathcal{V}_{k,j}$ denotes the valid visible context for the $j$-th token in block $k$, as rigidly constrained by the mask $A$. With these modifications, we train the model to fit in block-wise generation via a standard SFT.

The appended-block construction maximizes training efficiency. Standard in-place masking only replaces a small fraction of tokens, wasting computation on the majority of unmasked context tokens since the loss is only computed on masked positions. Conversely, our construction completely isolates the context prefix from the target blocks, allowing us to pack an arbitrary number of prediction blocks into a single sequence (up to the maximum context window), thereby computing parallel losses for all blocks in one forward pass.

\begin{table*}[t]
\centering
\caption{Main Results across diverse audio tasks. We report the absolute metric and its degradation ($\Delta$) relative to baseline. VITA-Base and VITA-MTP abbreviate the official VITA-Audio-Plus-Vanilla and VITA-Audio-Plus-Boost \cite{long2025vitaaudiofastinterleavedcrossmodal} models. For SQA, S $\rightarrow$ T evaluates the direct text response, and S $\rightarrow$ S evaluates the transcribed audio response.}
\label{tab:main_results}
\vspace{1mm}
\resizebox{\textwidth}{!}{
\begin{tabular}{ll c|cc | cc | c}
\toprule
\multirow{2}{*}{\textbf{Task and metric}} & \multirow{2}{*}{\textbf{Dataset}} & \multirow{2}{*}{\textbf{VITA-Base}} & \multicolumn{2}{c|}{\textbf{VITA-MTP}} & \multicolumn{2}{c|}{\textbf{Ours (Audio-NSP)}} & \multirow{2}{*}{\textbf{TPS}} \\
&&&  Metric & $\Delta$ Degradation & Metric & $\Delta$ Degradation & \\
\midrule
\multirow{5}{*}{\textbf{ASR} (WER $\downarrow$)} 
& WenetSpeech-meeting     & 7.12  & \textbf{9.38} & $+2.26$ & 9.39 & $+2.27$ & $2.83\times$ \\
& WenetSpeech-net \cite{zhang2022wenetspeech10000hoursmultidomain}         & 6.90  & 8.97 & $+2.07$ & \textbf{7.99} & $+1.09$ & $2.90\times$ \\
& AIShell-test \cite{bu2017aishell1opensourcemandarinspeech}            & 1.94  & 4.72 & $+2.78$ & \textbf{2.29} & $+0.35$ & $3.17\times$ \\
& LibriSpeech-clean \cite{panayotov2015librispeech}       & 2.00  & 3.13 & $+1.13$ & \textbf{2.88} & $+0.88$ & $3.42\times$ \\
& LibriSpeech-other       & 4.60  & 7.07 & $+2.47$ & \textbf{5.98} & $+1.38$ & $3.21\times$ \\
& \textit{Average}        & 4.51  & 6.65 & $+2.14$ & 5.71 & $+1.20$ & $3.11\times$ \\
\midrule
\multirow{7}{*}{\textbf{SQA} (ACC $\uparrow$)} 
& LlamaQuestion \cite{nachmani2023spoken} (S $\rightarrow$ T) & 75.6 & \textbf{76.3} & $+0.7$ & 75.4 & $-0.2$ & \multirow{2}{*}{$2.54\times$} \\
& LlamaQuestion (S $\rightarrow$ S) & 68.0 & 64.6 & $-3.4$ & \textbf{65.1} & $-2.9$ & \\
& TriviaQA \cite{joshi2017triviaqa} (S $\rightarrow$ T)      & 45.9 & \textbf{43.6} & $-2.3$ & 42.7 & $-3.2$ & \multirow{2}{*}{$2.49\times$} \\
& TriviaQA (S $\rightarrow$ S)      & 42.7 & 39.5 & $-3.2$ & \textbf{40.1} & $-2.6$ & \\
& WebQuestion \cite{berant2013semantic} (S $\rightarrow$ T)   & 45.0 & 44.2 & $-0.8$ & \textbf{45.3} & $+0.3$ & \multirow{2}{*}{$2.16\times$} \\
& WebQuestion (S $\rightarrow$ S)   & 41.7 & 40.0 & $-1.7$ & \textbf{40.5} & $-1.2$ & \\
& \textit{Average}        & 53.15  & 51.37 & $-1.78$ & 51.51 & $-1.64$ & $2.40\times$ \\
\midrule
\multirow{5}{*}{\textbf{TTS} (WER/CER $\downarrow$)} 
& Seed-test-zh \cite{anastassiou2024seedttsfamilyhighqualityversatile} (CER)      & 1.13  & 1.32 & $+0.19$ & \textbf{1.31} & $+0.18$ & $1.89\times$ \\
& Seed-test-en (WER)      & 1.85  & 2.21 & $+0.36$ & \textbf{2.13} & $+0.28$ & $1.93\times$ \\
& Seed-test-hard (WER)    & 10.21 & 12.05& $+1.84$ & \textbf{10.87}& $+0.66$ & $1.88\times$ \\
& LibriTTS-test-clean \cite{zen2019librittscorpusderivedlibrispeech} (WER)& 1.89 & 2.21 & $+0.32$ & \textbf{1.94} & $+0.05$ & $2.01\times$ \\
& \textit{Average}        & 3.77  & 4.45 & $+0.68$ & 4.06 & $+0.29$ & $1.93\times$ \\
\bottomrule
\end{tabular}
}
\end{table*}

\subsection{Modality-aware sequence prediction}
Unlike the training phase, inference operates one block at a time in a predict-verify-accept cycle.

As shown in Fig~\ref{fig:methods}(c), at each decoding step $t$, starting from the current sequence tail $x_t$, we append $W-1$ mask tokens $\mathbb{M}$ to get a mask block. The model predicts the probability distributions for this block in parallel, and samples tokens via the backbone's default strategies. Then we verify the prediction confidence to determine an optimal acceptance length $L$ ($1 \le L \le W$). Finally, we append these $L$ accepted tokens to the current sequence and discard the unaccepted part. This predict-verify-accept cycle repeats until an End-Of-Sequence (EOS) token is generated or the maximum length is reached.

The determination of $L$ is critical. As analyzed in Section 4.3, we observe a distinct modality gap: text tokens exhibit sharp probabilities, whereas acoustic tokens show flatter distributions and higher entropy. Applying a uniform, text-equivalent threshold to audio tokens limits acceptance to a single token per step, causing the generation to degenerate into autoregressive decoding. To prevent this, we propose a modality-aware dynamic truncation strategy. $L$ is adaptively defined based on modality-specific criteria $m_i \in \{\text{text}, \text{audio}\}$:
\begin{align}
  L = \max \{ k \mid \forall i \le k, \text{C}(\hat{x}_{t+i}) > \tau(m_i) \}
  \label{equation:eq5}
\end{align}
where $C(\cdot)$ denotes the Top-1 confidence or similar metrics. We assign $\tau_{\text{text}}=0.8$ to ensure semantic precision and $\tau_{\text{audio}}=0.2$ to accommodate acoustic diversity, enabling fluent audio generation despite the inherent high uncertainty.

\section{Experiments}

\subsection{Settings}

\textbf{Model and Training Configurations.} We utilize VITA-Audio-Plus-Vanilla \cite{long2025vitaaudiofastinterleavedcrossmodal} as our backbone model and fine-tune it on a subset of its open-source training corpus. Following SDLM \cite{liu2025sequentialdiffusionlanguagemodels}, we set the block length to $W=4$. Rather than fixing the number of appended blocks $K$, we adopt a dynamic packing strategy to maximize training efficiency. Specifically, for each sequence, we append blocks for all valid token positions if the total sequence length remains within the model's maximum context window ($L_{max}$). If it exceeds $L_{max}$, we uniformly sample $K$ starting indices until the length limit is reached. The model is trained using a learning rate of 5e-6 with a batch size of 256 for 140k steps.

\textbf{Benchmarks and Metrics.} We evaluate our method across several benchmarks spanning Automatic Speech Recognition (ASR), Spoken Question Answering (SQA), and Text to Speech (TTS). We employ Paraformer \cite{gao2023paraformerfastaccurateparallel} to transcribe Chinese speech and Whisper-large-v3  \cite{radford2022robustspeechrecognitionlargescale} to transcribe English speech. Generation quality is measured by Word Error Rate (WER) / Character Error Rate (CER) for ASR/TTS and Accuracy (ACC) for SQA. The inference speedup is reported as Tokens Per Step (TPS). It is calculated as the total number of generated tokens divided by the number of forward passes, representing a hardware-agnostic, theoretical acceleration ratio.

\subsection{Main results}

\textbf{High Acceleration and Quality Preservation in Understanding Tasks.} The main experimental results are summarized in Table~\ref{tab:main_results}. Our method demonstrates substantial acceleration across diverse tasks, achieving up to a $3.42\times$ speedup. Importantly, compared to the Multi-Token Prediction baseline (VITA-MTP), Audio-NSP significantly better preserves the generation quality of the original autoregressive model. In ASR tasks, MTP suffers from a severe performance drop (e.g., a $+2.78\%$ WER degradation on AIShell). This indicates that forcing fixed-length token generation derails the model's precise acoustic recognition. Conversely, our adaptive mechanism effectively prevents this degradation, restricting the WER increase to a marginal $+0.35\%$ while maintaining a $3.17\times$ speedup. Similar advantages in accuracy retention are observed in multi-modal reasoning scenarios (SQA).

\textbf{Superior Audio Fidelity in TTS.} For audio generation tasks (TTS), Audio-NSP strictly outperforms MTP in generation quality across all evaluated benchmarks, achieving consistently lower WER and CER. While the speedup in TTS ($\sim 1.9\times$) is more moderate compared to ASR ($\sim 3.0\times$), this is a deliberate consequence of our modality-aware design. Continuous acoustic representations exhibit inherently high entropy and have extremely low error tolerance. To prevent highly uncertain acoustic variations from corrupting audio fidelity, our system intelligently falls back to finer-grained generation steps. Thus, it successfully maintains high audio quality while still delivering nearly a $2\times$ acceleration.

\subsection{Ablation and analysis}
To investigate the optimal configuration for blockwise inference, we conducted ablation studies on the TTS task using a random subset of the Seed-test-en \cite{anastassiou2024seedttsfamilyhighqualityversatile} dataset.

\begin{figure}[t]
  \centering
  \includegraphics[width=\linewidth]{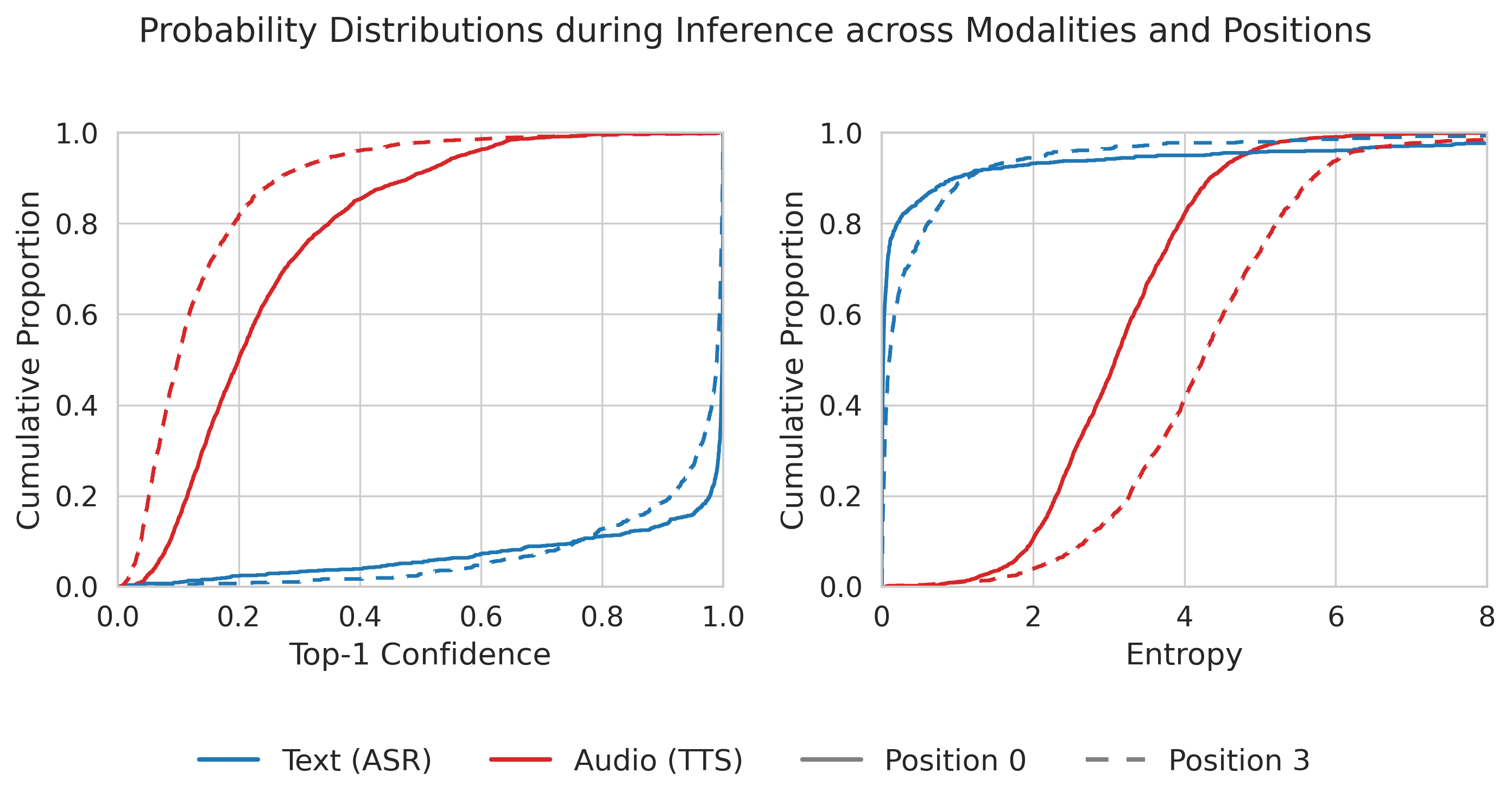} 
  \caption{Cumulative Distribution Function (CDF) of token confidence (left) and entropy (right). Text tokens exhibit sharp, high-confidence probabilities, whereas acoustic tokens display flatter distributions and higher entropy. The distributions are calculated from ASR/TTS task done on dataset seed-en \cite{anastassiou2024seedttsfamilyhighqualityversatile}.}
  \label{fig:cdf}
\end{figure}

\textbf{The Modality Gap and the Necessity of Decoupling.} We analyzed the confidence and entropy distributions of generated tokens. As illustrated in Fig~\ref{fig:cdf}, a distinct modality gap is observed. Text tokens exhibit sharp distributions with high confidence, whereas audio tokens show significantly flatter distributions. Statistics reveal that for audio tokens, seemingly low Top-1 scores like 0.4 already represent quite certain prediction. 

We hypothesize that this gap stems from the inherent \textit{one-to-many mapping} nature of speech generation  \cite{ren2022fastspeech2fasthighquality,borsos2023audiolmlanguagemodelingapproach}. Unlike text, a single semantic unit in speech can be realized through diverse acoustic variations, such as pitch, duration, and prosody. This continuous latent space forces audio tokens to distribute their probability mass more broadly, resulting in higher entropy. Consequently, imposing a text-calibrated strict threshold on audio forces single-token acceptance, reverting the process to naive autoregressive decoding. This justifies our modality-aware design, which decouples the validation criteria for text and audio.

\begin{figure}[t]
  \centering
  \includegraphics[width=\linewidth]{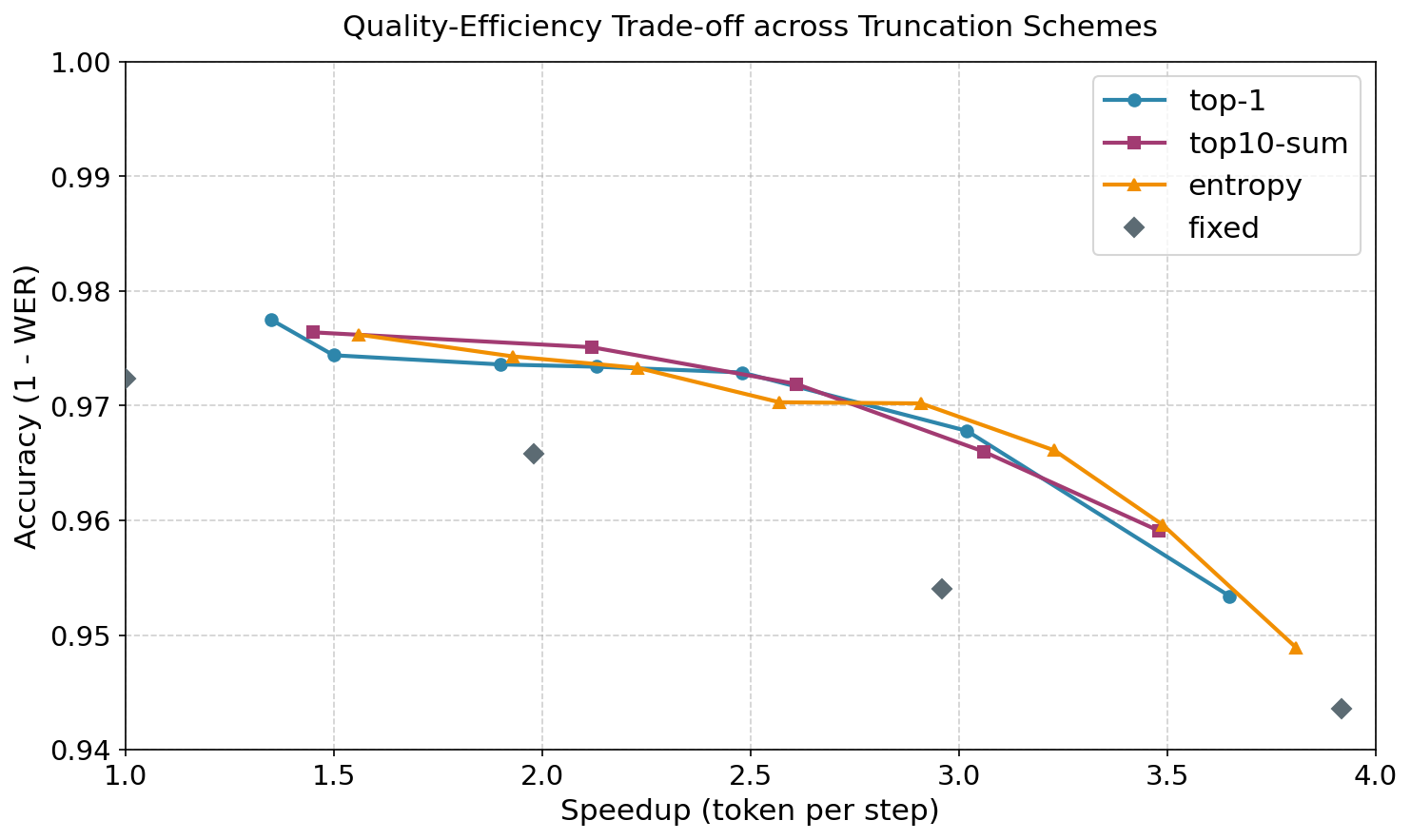}
  \caption{Quality-Efficiency Trade-off. Continuous dynamic truncation yields a smooth Pareto frontier and outperforms fixed-step decoding at comparable speedups.}
  \label{fig:trad-off}
\end{figure}

\textbf{Modality-Aware Dynamic Truncation vs. Fixed-Step.} To evaluate the quality-efficiency trade-off, we sweep the audio threshold $\tau_{audio}$ across a range of 0.05 to 0.4, measuring generation quality via 1-WER and speed via TPS. For the fixed-step baseline, we vary the constant acceptance length $k$, where the empirical TPS is naturally bounded by early sequence termination upon encountering an EOS token.

As shown in Fig~\ref{fig:trad-off}, the dynamic strategy consistently outperforms the fixed-step approach. This superiority manifests in two aspects. First, it achieves a better overall quality-speed Pareto frontier by aggressively accepting tokens during stable acoustic segments and safely falling back to finer steps at complex boundaries. Second, sweeping the continuous threshold provides flexible and fine-grained acceleration control. In contrast, fixed-step decoding is restricted to rigid discrete points, limiting its adaptability to specific deployment latency budgets. Based on this trade-off curve, we can select an optimal $\tau_{audio}$ that maximizes acceleration while maintaining acceptable quality. A similar selection process is applied to determine the text threshold.

\textbf{Exploration of Verification Metrics.} Finally, we explored three distinct metrics to quantify uncertainty for dynamic truncation: Top-1 confidence, Top-10 sum, and Entropy. Their specific definitions are $\max_{v \in \mathcal{V}} P(v)$ for Top-1 confidence, $\sum_{i=1}^{10} P_i$ for Top-10 sum and $-\sum_{v \in \mathcal{V}} P(v) \log P(v)$ for Entropy, where $\mathcal{V}$ is the vocabulary and $P(v)$ is the predicted probability for token $v$. 

As shown in Fig~\ref{fig:trad-off}, identifying appropriate parameter ranges allows all three metrics to achieve comparable trade-offs. We avoid a strict ranking among them, as their marginal differences are easily overshadowed by random variance. Instead, this consistent performance highlights our framework's robustness to the choice of truncation metric. Furthermore, Table~\ref{tab:metrics_comparison} details their relative advantage ranges, providing multiple viable configurations for dynamic truncation. Among them, Top-1 confidence remains an attractive default choice for practical deployment due to its zero-overhead computational simplicity.

\begin{table}[h]
\centering
\caption{Comparison of alternative verification metrics at their advantage range for audio generation.}
\label{tab:metrics_comparison}
\vspace{2mm}
\resizebox{\columnwidth}{!}{
\begin{tabular}{lccc}
\toprule
\textbf{Metric} & \textbf{Threshold} & \textbf{Speedup(TPS)} & \textbf{WER (\%) $\downarrow$} \\
\midrule
Top-1 Confidence & $> 0.20$ & $2.13\times$ & $2.64$ \\
Top-10 Sum  & $>0.60$ & $2.61\times$ & $2.81$ \\
Entropy     & $ < 4.50$ & $3.23\times$ & $3.39$ \\
\bottomrule
\end{tabular}
}
\end{table}

\section{Conclusion}
We presented Audio-NSP, a novel framework transforming autoregressive LALMs into blockwise generators without architectural modifications. Through rigorous entropy analysis, we identified the inherent uncertainty of audio tokens and proposed a modality-aware dynamic decoding mechanism to mitigate degradation in speech synthesis. Our method achieves a superior Pareto frontier between speed and fidelity compared to fixed-step approaches, delivering $1.89\times$ to $3.42\times$ speedups across diverse tasks. 

\section{Acknowledgements}
This work was supported by National Natural Science Foundation of China (62076144) and National Natural Science Foundation of China (13\&ZD189).
\section{Generative AI Use Disclosure}
During the preparation of this manuscript, the authors used generative AI tools exclusively for the purpose of language editing and manuscript polishing to improve readability. These tools were not used to generate any core scientific ideas, experimental data, or technical contributions. All authors have thoroughly reviewed and approved the final version of the manuscript, and assume full responsibility for the integrity and entirety of its content.

\bibliographystyle{IEEEtran}
\bibliography{mybib}

\end{document}